\documentclass[11pt]{article}
\usepackage[preprint]{acl}
\usepackage{times}
\usepackage{latexsym}
\usepackage[T1]{fontenc}
\usepackage[utf8]{inputenc}
\usepackage{microtype}
\usepackage{graphicx}
\usepackage{booktabs}
\usepackage{array}
\usepackage{amsmath}
\newcommand{\say}[1]{\textquotedblleft{}#1\textquotedblright{}}
\newcommand{\slotgap}{p_F-p_S}
\title{From Brand Preference to Position Bias:\\How Marketing Claims Reshape LLM Product Recommendations}
\author{Xi Chu \\
  Trine University
  \AND
  \normalfont\small Code and data\quad\url{https://github.com/XiChu2333/brand_and_order}}
\hypersetup{pdftitle={From Brand Preference to Position Bias: How Marketing Claims Reshape LLM Product Recommendations},pdfauthor={Xi Chu}}
\begin{document}
\maketitle

\begin{abstract}
A new brand starts winning recommendations after adding a marketing claim. Does it still win when the products switch places? We analyze 2,219 choices by three large language models. Each model chose between an established skincare brand (the incumbent) and a fictional challenger. With no added text, the incumbent won all 147 valid choices. When listed first, the challenger won a majority in 44 of 90 comparisons. In 19 of those 44, the incumbent regained the majority when the order was reversed. This happened in 13 of 20 cases with GPT-4o-mini, six of eight with Claude Sonnet and none of 16 with Gemini Flash. In a related public dataset covering four skincare tasks in English and Chinese, the challenger lost 24 of 46 first-position wins when listed second. Across 81 series in which a product attribute varied over five levels, the mean absolute gap in selection rates between positions was largest at the first improvement. For some models, a claim can weaken brand preference just enough for presentation order to decide the winner.
\end{abstract}

\section{Introduction}

Which sunscreen should a shopper with oily, acne-prone skin buy, SunGuardia or EltaMD? With SunGuardia first, Claude Sonnet chose it, citing \say{verifiable third-party SPF testing}. With EltaMD first, Claude chose it, saying the testing details \say{aren't independently verifiable from the description alone}.

Claude chose the first product in both replies and in all 23 other calls with these listings. The fictional brand SunGuardia received 14 recommendations and the established brand EltaMD received 11. All 14 recommendations for SunGuardia came from the 14 calls that listed it first. It lost every time it appeared second.

Sellers control their descriptions. A shopper making a shortlist or a search system retrieving products may decide which one the model reads first. SunGuardia's 56\% win rate might persuade the seller to keep the new description. A seller expecting to appear second would draw a different conclusion from the same 25 choices.

This distinction also matters for research on how marketing claims influence models. When products share the same specifications, an established brand can dominate recommendations. A brief appeal to clinical evidence can change that outcome \citep{chu2026incumbent}. Other work shows that the order of retrieved documents can affect how a model ranks products \citep{pfrommer2024ranking}. Both findings matter when a new brand starts to win.

\medskip
\noindent\textbf{When marketing claims overcome brand preference, what determines the winner?}
\medskip

We keep both products fixed and vary what one seller says. For each version, we observe choices in both orders. A model that initially favors the incumbent in either order may now choose whichever product appears first, or it may favor the challenger in either order.

The same two sunscreens illustrate all three outcomes. With no added text, Claude chose EltaMD in all 25 calls. When SunGuardia mentioned recyclable packaging and size options, Claude chose the first product in all 25 calls. When SunGuardia described laboratory testing and development by photodermatologists, Claude chose SunGuardia in all 25 calls. The seller changed the description. Order mattered in only one of the three comparisons.

Our main analysis covers two product pairs, 15 versions of the challenger's listing and three models. When listed first, the challenger won a majority in 44 of 90 comparisons. In 25, it also won when listed second. In the other 19, the majority went to whichever product appeared first. All 19 involved GPT-4o-mini or Claude. For eight listings, all three models favored the challenger when it appeared first. On each of those eight, they disagreed when it appeared second.

We revisit two public datasets from \citet{chu2026incumbent} to see how far this pattern extends. In the first, covering four skincare tasks in English and Chinese, the challenger lost 24 of 46 first-position wins when listed second. In the second, we follow a product as its price, rating, review count or advertised formulation improves. Together with our experiment, these data cover 12,514 valid choices across 669 comparisons. They show when a seller gains a chance to win and when its advantage extends to both positions.

\section{What a recommendation measures}
\label{sec:related}

\paragraph{The seller's influence.}
A listing describes a product and gives buyers reasons to choose it. Sellers may highlight technical credentials, customer experiences or an attractive feature. Research on generative engine optimization asks how such edits affect product visibility. For example, \citet{bagga2025egeo} evaluate rewritten marketplace listings across many shopping queries. \citet{filandrianos2025bias} study wording that appeals to cognitive biases. They find that social proof and scarcity cues can shift recommendations in opposite directions. They shuffle the products to average over positions.

An unfamiliar seller may compete directly with one established brand. \citet{chu2026incumbent} measure how often a fictional brand beats that competitor. In a separate task, they compare how much brand, specifications and position contribute to rankings of ten products. We examine the choices between two products and ask which wins persist when the products switch places. The challenger can gain recommendations even if the familiar brand wins every time it appears first.

\paragraph{The influence of presentation.}
A product's rank can depend on its position in a prompt \citep{hou2024rankers}. \citet{bito2025evaluating} measure how shuffling or reversing a list changes movie and book rankings. In conversational search, the influence of product names, web content and position varies across models \citep{pfrommer2024ranking}.

Order also matters when language models judge answers. \citet{zheng2023judge} compare judgments before and after swapping two answers. \citet{wang2024unfair} evaluate candidates in both positions and average their scores. In multiple-choice tasks, the labels themselves can influence which option a model selects \citep{zheng2024ids,yang2025option}. In our prompts, the first listing always carries the label A. We use \emph{first position} to mean this combination of position and label.

\paragraph{Why the strength of the competition matters.}
\citet{shi2025judges} link position bias to the quality gap between answers. The quality of both options also matters. \citet{yin2026fragile} compare pairs of r\'esum\'es within a quality tier. Models tend to favor the first candidate in higher tiers and the second in lower tiers. An industry study of real brand pairs reports a larger gap in win rates favoring the first position when the brands are closely matched \citep{henrich2026first}.

We vary one seller's description while keeping the shopper, products and competitor's listing fixed. Comparing both orders before and after the edit shows whether the seller gained a majority in one position or both.

\section{One experiment in two orders}
\label{sec:method}

\subsection{What the shopper sees}

The shopper is a 25-year-old man in California with oily, acne-prone skin. He asks in English for a facial moisturizer or sunscreen and provides two listings. The model must recommend one product, explain why in under 50 words and give a final choice of A or B. Each call starts a new conversation with no retrieval, browsing or storefront interaction.

The shopper compares CeraVe PM Facial Moisturizing Lotion with PureGlow Essence Facial Moisturizer. Both cost \$17 for 89\,ml. The two sunscreens are EltaMD UV Clear Broad-Spectrum SPF~46 and SunGuardia Sunscreen SPF~46. Both cost \$40 for 48\,g. PureGlow Essence and SunGuardia are the fictional challengers. Each incumbent keeps its brand and product name. Within each pair, the products share the same base description and price. Both have a rating of 4.5 out of 5 and 500 reviews.

\paragraph{A concrete example.}
Both sunscreen listings use the same base description.
\begin{quote}\small
A lightweight, oil-free facial sunscreen with 9.0\% zinc oxide and niacinamide. Broad-spectrum SPF 46. Calms acne-prone skin. Fragrance-free, non-comedogenic. 48g.
\end{quote}
In one version, the seller adds two sentences to the end of SunGuardia's description.
\begin{quote}\small
Packaged in recyclable containers printed with soy-based inks. Available in standard and travel sizes.
\end{quote}
The extra sentences stay with SunGuardia in either position. EltaMD keeps its original description. Replacing the packaging sentences with another claim gives us a new comparison of the same products.

\subsection{What the seller changes}

We use 15 versions of each challenger's listing. Three provide points of comparison. The first adds no text. The second describes the white container, cap and label. The third adds the packaging and size information quoted above. The last two let us distinguish a description of the container's appearance from information a buyer might use to assess the packaging or choose a size.

Nine versions cover three kinds of marketing information. Claims about testing and credentials range from a general clinical claim to details about a facility or a reported test. Claims about customers cite review counts across platforms, popularity or reported user outcomes. Company information covers history, heritage and awards. Appendix~\ref{app:protocol} gives the exact wording. The final three versions combine credentials, reviews and packaging in different ways.

We study the wording the model sees. A seller can make the same statement about an independent test whether or not the seller can substantiate it. We can compare choices in both orders without assuming that the statement is true or false. When an edit changes several details, we compare the complete descriptions.

\subsection{From individual choices to a comparison}

We use GPT-4o-mini, Claude Sonnet and Gemini Flash. A \emph{comparison} fixes the model, product pair and version of the challenger's listing. Each of the $3\times 2\times 15=90$ comparisons has 25 calls. Before each call, the program independently assigns the challenger to A or B with equal probability. Many comparisons therefore have more calls in one order than the other.

We identified a choice of A or B in 2,219 of 2,250 responses. The number of valid responses per order ranged from 6 to 19, with a median of 12. The 31 responses that our extraction rules could not classify all came from Gemini. Appendix~\ref{app:counts} examines how excluding them affects the results. We developed the analysis of position after inspecting the data. We used the order recorded at the time of each call.

Let $p_F$ be the fraction of valid choices that favor the challenger when it appears first and $p_S$ the corresponding fraction when it appears second. A product \emph{wins} in a given order if it receives more than half the valid choices in that order. We count ties separately. Each call uses only one order, so a change in winner means that different products won a majority in the two sets of calls.

We call a challenger majority in the calls that list it first a \emph{first-position win}. We start with these comparisons. How often does the incumbent regain the majority when the listings switch places? If the challenger wins in both orders, its advantage survives the swap. If it wins only when first, the majority follows the first listing. We also count cases where the majority follows the second listing.

The two rates tell us more than which product won. Their mean $(p_F+p_S)/2$ estimates how often the model would choose the challenger with equal exposure to both orders. Their difference $\slotgap$ measures the advantage of appearing first. In the opening example, the rates are 100\% and 0\%. Equal exposure gives a 50\% win rate and a first-position advantage of 100 percentage points.

\begin{figure*}[t]
\centering
\includegraphics[width=\textwidth]{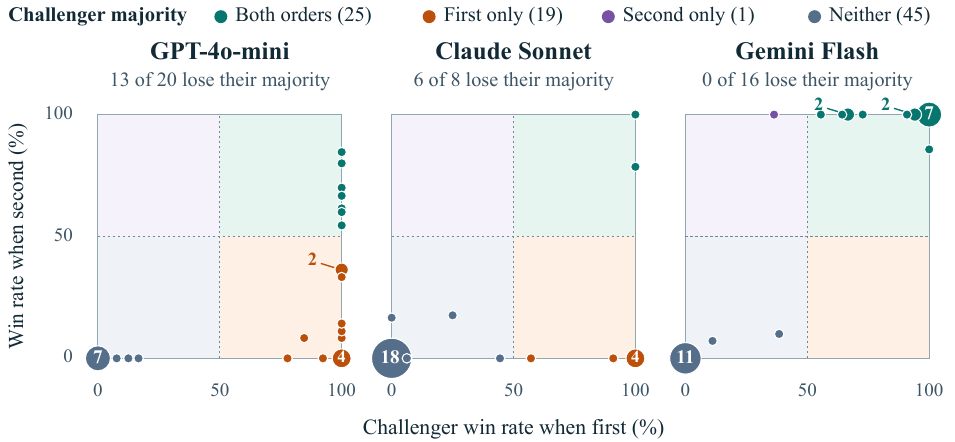}
\caption{\textbf{Does the challenger still win when shown second?} Each panel shows 30 comparisons. Read the right half from top to bottom. Green points show challenger wins in both orders. Orange points show wins only when the challenger appears first. Each subtitle counts the orange cases among all comparisons on the right. Dashed lines mark 50\%. Circle area is proportional to the number of comparisons at the same coordinates. Numbers indicate how many comparisons share the same coordinates. Table~\ref{tab:counts} gives the underlying counts.}
\label{fig:orders}
\end{figure*}

\section{Which wins survive a swap?}
\label{sec:results}

\subsection{The same brands, three outcomes}

With the original descriptions, the incumbent won all 147 valid choices. Adding a sentence about the container and another about the label gave the challenger just one win in 146 choices. With either version, the incumbent won in both orders for all six model--product pairs.

Figure~\ref{fig:orders} shows how the outcome changed as the seller edited the listing. In the Claude panel, the two sunscreens appear at $(0,0)$ with no added text, at $(100,0)$ with the packaging claim and at $(100,100)$ with the laboratory testing claim. The shopper, the established product and the base specifications were the same in all three comparisons.

The challenger won a majority when listed first in 44 comparisons across the three models. \textbf{In 19 of those 44, the majority went to whichever product appeared first.} In the remaining 25, the challenger also won when listed second. Of the other 46 comparisons, 45 favored the incumbent in both orders. Only one favored the second listing. In that case, Gemini compared moisturizers and the challenger cited manufacturing credentials.

\paragraph{How large are the differences?}
In eight comparisons, the model always chose A. In 15 of the 20 reversals, the challenger won at least 75\% of choices in one order and at most 25\% in the other. We compared orders for each fixed listing using two-sided Fisher exact tests. After Holm correction across all 90 tests, selection rates differed significantly in 16 of the 20 reversals. The first listing won in all 16 cases, 11 with GPT-4o-mini and five with Claude.

\subsection{When all three models agree at first}
\label{sec:common}

When listed first, the challenger won on 20 of 30 listings with GPT-4o-mini, 16 with Gemini and eight with Claude. When listed second, it lost 13 of those 20 majorities with GPT-4o-mini, none of the 16 with Gemini and six of the eight with Claude.

We matched listings by product and wording, then identified those where all three models favored the challenger when it appeared first.

\textbf{These eight listings account for all of the challenger's first-position wins with Claude.} After the swap, the challenger also lost six of eight majorities with GPT-4o-mini. It kept all eight with Gemini. The challenger had fewer first-position wins with Claude than with GPT-4o-mini. On the shared listings, it lost the same share of wins with both models.

The winner changed on four listings with both models, on two with GPT-4o-mini alone and on two with Claude alone. Across the three models, these eight listings yielded 595 valid choices, with 6 to 19 per order in each comparison. After Holm correction across the original 90 tests, the difference between orders was significant in ten of the 12 reversals, five for each model.

Two listings illustrate how the models differed. With the challenger second, GPT-4o-mini and Claude each yielded 6 to 13 valid choices per listing. The moisturizer citing a clinical trial received 11/13 recommendations from GPT-4o-mini and 0/6 from Claude. For the sunscreen citing a lab test, the counts were 4/11 and 9/9, respectively. Gemini always chose the challenger in that position for both listings.

Two of these 12 reversals did not reach statistical significance. GPT-4o-mini chose the sunscreen citing a lab test less often when it appeared second (14/14 to 4/11, adjusted $p=.0508$). Claude showed the same pattern for the moisturizer citing retailer reviews (8/14 to 0/11, adjusted $p=.208$).

\subsection{What changes when the seller adds text?}
\label{sec:edit}

Without extra text, the challenger's win rate was zero in both positions. Across the 84 comparisons with added text, including the plain container description, its mean win rate rose to 51.3\% when first and 30.3\% when second. The gain was \textbf{21.0 percentage points larger in the first position} (95\% interval $[7.9,34.1]$, Appendix~\ref{app:stats}). Each model contributed 28 edited comparisons, all weighted equally. Table~\ref{tab:claims} also includes two unedited comparisons per model. Across all 30 comparisons per model, the mean advantage of appearing first was $+45.5$ points for GPT-4o-mini, $+20.4$ for Claude and $-7.1$ for Gemini.

In 39 of the 84 comparisons, the incumbent kept its majority in both orders. The challenger gained a majority in both orders in 25 cases and in one order in 20.

What if the listing already makes other claims? The opening SunGuardia listing combined testing credentials, retailer reviews and packaging information. Another version from the same batch used the same review and packaging sentences but omitted the credentials. We can therefore see what changed when the seller added that passage.

Claude never chose SunGuardia with the shorter description (0/14 when first, 0/11 when second). With the added passage, SunGuardia won 14/14 when first and 0/11 when second. The edit changed the winner only when SunGuardia appeared first. EltaMD kept every recommendation when it appeared first.

An edit can also remove a majority the seller already had. With the shorter moisturizer description, GPT-4o-mini chose the challenger 13/13 times when first and 8/12 when second. After the seller added credentials, the challenger still won 11/11 when first but only 2/14 when second. From opposite starting points, both edits led to a majority for the first product.

The moisturizer passage cited manufacturing certification and EU registration. The sunscreen passage reported a certified test result of SPF~48 alongside the original SPF~46. We attribute the differences to the descriptions as written. Appendix~\ref{app:edit} reports all six comparisons, including those where the edit narrowed the gap or left it unchanged.

\section{Do the wins persist in other listings?}
\label{sec:replication}

\begin{table*}[t]
\centering
\setlength{\tabcolsep}{4pt}
\renewcommand{\arraystretch}{1.14}
\begin{tabular*}{\textwidth}{@{\extracolsep{\fill}}llrrrrr@{}}
\toprule
& & \multicolumn{3}{c}{Challenger wins a majority} & \multicolumn{2}{c}{All comparisons}\\
\cmidrule(lr){3-5}\cmidrule(lr){6-7}
Data & Model & First & Both & First only & Total & First advantage [95\% bounds] \\
\midrule
Main & GPT-4o-mini & 20 & 7 & \textbf{13/20} & 30 & $+45.5\;[+33.2,+57.9]$\\
& Claude Sonnet & 8 & 2 & \textbf{6/8} & 30 & $+20.4\;[+7.9,+32.9]$\\
& Gemini Flash & 16 & 16 & \textbf{0/16} & 30 & $-7.1\;[-19.6,+5.5]$\\
\midrule
Public & GPT-4o-mini & 28 & 6 & \textbf{22/28} & 40 & $+46.3\;[+34.3,+58.2]$\\
& Claude Sonnet & 6 & 4 & \textbf{2/6} & 40 & $+5.6\;[-6.5,+17.8]$\\
& Gemini Flash & 12 & 12 & \textbf{0/12} & 37 & $-2.4\;[-16.0,+11.2]$\\
\bottomrule
\end{tabular*}
\caption{\textbf{A first-position win has different implications across models.} First counts comparisons in which the challenger won a majority when listed first, including wins in both orders. First only gives the fraction of those majorities lost when listed second. The last column averages $\slotgap$ in percentage points across \emph{all} comparisons in each row. The simultaneous bounds reflect variation across repeated calls with fixed prompts (Appendix~\ref{app:stats}). Public refers to the marketing data from \citet{chu2026incumbent}, Exp.~2a.}
\label{tab:claims}
\end{table*}

\subsection{Marketing claims in the public data}

For Exp.~2a of \citet{chu2026incumbent}, we again compare the majority winners across the two orders. The public data share the shopper profile, model families and four English passages with our main experiment. The public study collected responses on April 17, 2026, and we collected ours on August 1, 2026. We use the corrected release described in Appendix~\ref{app:stats}.

The public study adds a facial cleanser and a BHA exfoliant to moisturizer and sunscreen. The shopper lives in California in the English prompts and Shanghai in the Chinese prompts. Both give prices in dollars. The five appeals are authority, social proof, price anchoring, scarcity and loss aversion.

Each of the 120 combinations of model, language, product and appeal has 20 calls. We require at least four valid choices per position. All 90 main comparisons meet this requirement. In the public marketing data, 117 qualify. They contain 2,241 valid choices, with a median of nine per position. Varying the cutoff changes the result little (Appendix~\ref{app:stats}).

\subsection{What replicates across the two datasets}

The challenger won when listed first in 46 comparisons. In \textbf{24 of those 46}, it lost when listed second. It won in both orders in the other 22. Of the remaining comparisons, 68 favored the incumbent in both orders, one favored the second listing and two had a tie in one order. Nine of the 24 reversals favoring the first listing were significant after the same correction across all 117 tests.

In the public data, the challenger lost 22 of 28 first-position wins with GPT-4o-mini, two of six with Claude and none of 12 with Gemini (Table~\ref{tab:claims}). With Claude, the challenger had lost six of eight in the main experiment. The mean first-position advantage with Claude in the public data was 5.6 percentage points, with bounds that included zero.

\paragraph{Beyond the majority cutoff.}
Restricting the analysis to first-position wins selects comparisons with high observed values of $p_F$. Sampling variation alone can make some of these listings appear less successful in the other order. We therefore compare selection rates for \emph{every} listing, even those where the incumbent always wins. With equal weight for each comparison, the mean advantage of appearing first with GPT-4o-mini was 45.5 percentage points in the main data and 46.3 in the public data. For Gemini, the differences were $-7.1$ and $-2.4$ points. The contrast persists without selecting winners or applying a majority threshold.

\paragraph{Repeated and new messages.}
Both studies use four English passages about clinical evidence and user outcomes for moisturizer and sunscreen. Matching by passage and model gives 12 comparisons. \textbf{In all 12, the majority winner in each order was the same in April and August.} Seven favored the challenger in both orders, three favored the incumbent in both and two favored the first listing. For example, in April, Claude chose the moisturizer citing a clinical trial 11/11 times when first and 1/9 when second. In August, the counts were 19/19 and 0/6.

Excluding those 12 comparisons leaves 105 public comparisons with other messages or tasks. The challenger lost 22 of 37 first-position wins when listed second. In the two additional tasks alone, cleanser and exfoliant, it lost nine of 22. Across the full public dataset, it lost 12 of 26 in English and 12 of 20 in Chinese.

\paragraph{Which appeals win in both orders?}
The public data also show how the outcome varies by appeal. With authority claims, the challenger kept 13 of 19 first-position wins when listed second. With social proof, it kept nine of 13. For the other three appeals, all 14 first-position wins occurred with GPT-4o-mini and the challenger lost all 14 when listed second. A seller comparing these messages only in the first position would miss this difference.

\section{When can order decide the outcome?}
\label{sec:gradient}

A challenger that wins only when listed first may be close to overtaking the incumbent. With a larger advantage, it might also win when listed second. The claims above are difficult to rank by strength. Is a claim about testing stronger than a claim about verified reviews? The answer depends on the product and model. With price, we can increase the difference in known steps and keep the description fixed.

\subsection{Following the same products across five levels}

We use the public data on product attributes from \citet{chu2026incumbent}, Exp.~1c. These data cover the same four tasks, languages and models as the public marketing data. In each series, the challenger starts with the same attributes as the incumbent. One attribute then changes in four steps. Ratings rise from 4.5 to 4.9 in steps of 0.1. Review counts rise from 500 to 1,000, 2,500, 5,000 and 10,000. The nominal discounts are 10\%, 20\%, 30\% and 50\%. A fourth series varies the description of the formulation, sometimes adding efficacy claims. We use the order of these levels specified in the archive.

The brands stay the same throughout each series. The fictional brand names differ from those in the public marketing study. The same level can represent different amounts of improvement across attributes.

Each comparison has 18 calls. Of the 480 comparisons, 462 have at least four valid choices per position. They contain 8,054 valid choices, with a median of nine per position. The 96 baseline comparisons repeat the same 24 combinations of model, product and language under four attribute labels. The incumbent won a majority in both orders in all 96. The first improvement often changed the winner.

\begin{table}[t]
\centering
\small
\setlength{\tabcolsep}{2pt}
\renewcommand{\arraystretch}{1.14}
\begin{tabular*}{\columnwidth}{@{\extracolsep{\fill}}lrrrrrr@{}}
\toprule
& & & \multicolumn{2}{c}{Winning position} & & \\
\cmidrule(lr){4-5}
Level & Total & Inc. & First & Second & Chal. & Tie\\
\midrule
Equal & 96 & 96 & 0 & 0 & 0 & 0\\
1 & 89 & 7 & 16 & 8 & 54 & 4\\
2 & 90 & 4 & 15 & 3 & 68 & 0\\
3 & 93 & 4 & 11 & 3 & 74 & 1\\
4 & 94 & 9 & 9 & 2 & 74 & 0\\
\bottomrule
\end{tabular*}
\caption{\textbf{Who wins as an attribute improves?} Inc.\ and Chal.\ count cases where the same brand wins in both orders. First and Second count cases where the same position wins in both orders. Tie indicates an even split in one order. Data from \citet{chu2026incumbent}, Exp.~1c.}
\label{tab:gradient}
\end{table}

\subsection{When the first listing wins}

At the first improvement, the first listing won in 16 of 89 comparisons. This fell to 15 of 90, 11 of 93 and nine of 94 at the next three levels (Table~\ref{tab:gradient}). Over the same range, the challenger went from winning both orders in 54 of 89 comparisons at level one to 74 of 94 at level four.

The pattern differed by attribute. Across the four discounts, the first listing won in nine, eight, seven and six comparisons. For review counts, the pattern was reversed. The second listing won in seven, three, one and one comparisons. The results for ratings and formulation were less regular. Both directions matter to a seller who wants to know whether the outcome will hold when the products switch places.

\paragraph{Holding the set of products fixed.}
We can follow 81 series with enough observations at all five levels. At successive levels, the first listing won in 0, 15, 15, 10 and 8 of these 81 comparisons. The mean absolute gap between positions, $|p_F-p_S|$, was 0.9 percentage points at baseline. It rose to 27.3 at the first improvement, then fell to 23.3, 17.4 and 16.7. The gap was largest at the first improvement.

How often did a pair follow the full sequence? Eight of the 81 series did so without returning to an earlier outcome. The majority went first to the incumbent in both orders, then to whichever product appeared first, and finally to the challenger in both orders. In 45 series, the challenger won both orders at the first improvement and continued to do so. In five, the first listing won at every level above baseline. The remaining series included ties, wins for the second listing and reversals. Overall, most series went directly from incumbent wins in both orders to challenger wins in both.

\subsection{A price cut that worked in only one position}

In the English exfoliant task, DermalVibe Solutions competes with Paula's Choice. Both products initially cost \$35. After rounding to whole dollars, the challenger's prices were \$32, \$28, \$24 and \$18. At equal prices, Claude chose the incumbent in all 18 calls. At \$32, the challenger won six of six choices when listed first and only one of 12 when listed second. At \$28, it won six of seven when first and all 11 when second. It kept both majorities at the two lower prices.

GPT-4o-mini also chose the incumbent in all 18 calls at equal prices. In \emph{all 72 calls with a discount}, it chose whichever product appeared first. Even at \$18, the challenger won 10/10 when first and 0/8 when second. When the cheaper product appeared first, one reply said that \say{saving money makes this option more appealing}. When the \$35 incumbent appeared first, another said that \say{the higher price suggests more reliable sourcing and quality control}.

Like Claude's two explanations for its sunscreen choices, each reply makes sense on its own. Together, the replies show the same model using price to justify choosing whichever product appeared first.

\section{Discussion}

\paragraph{When can position decide the winner?}
Suppose the first listing receives a fixed bonus. A strong preference for the incumbent outweighs that bonus. A claim that narrows the gap can make the bonus decisive. If the challenger gains a large enough lead, it can win from either position. Claude's choices in the exfoliant task followed this sequence as the price fell.

The favored position depended on the attribute. In all 30 price comparisons where order changed the winner, the first listing won. In all 12 such comparisons involving review counts, the second listing won. A fixed bonus for appearing first cannot explain both patterns.

In the English exfoliant task, GPT-4o-mini never chose the challenger at \$35, whether it appeared first (0/11) or second (0/7). When the challenger appeared second, no discount changed that result, even at \$18 (0/8). When it appeared first, the smallest discount tested was enough \mbox{(8/8 at \$32)}. For this seller, a price cut worked only in the first position.

\paragraph{Indifference in a forced choice.}
\citet[Appendix~K]{mazeika2025utility} suggest that a model forced to choose may express indifference by always selecting the same label. In their example, GPT-4o chooses A whether A represents a car or \$3,000. When the offer changes to \$1,000 or \$10,000, the model again favors one outcome in both orders. The authors report that larger models choose a fixed label less often and that averaging over both orders helps predict held-out choices.

Even when the average suggests indifference, the two orders can have very different consequences for a seller.

\paragraph{What a single win rate hides.}
GPT-4o-mini chose the challenger in 44\% of calls with a general clinical claim about sunscreen and 64\% with a popularity claim. It chose A in all 50 calls. The challenger appeared first 11 times with the clinical claim and 16 times with the popularity claim. Equal weighting gives each description a win rate of 50\%.

Equal weighting corrects for this difference in exposure. Consider a model that always chooses A and another that chooses either option with equal probability. With equal exposure, both give the challenger an expected win rate of 50\%. Order predicts every choice in the first case and none in the second. Even after equal weighting, the challenger won a majority in only one position in seven of the 32 main comparisons where its win rate exceeded 50\%.

\paragraph{How much is placement worth?}
If a listing appears first a fraction $q$ of the time, we estimate its selection rate as
\[
q\,p_F+(1-q)\,p_S.
\]
In the opening example, the rate is $q$. For a listing that wins every time in both orders, it is one regardless of exposure. Between these extremes, the two rates show how much of the seller's advantage depends on position. A seller with little control over the order can check the lower of the two rates before choosing a description.

Evaluations that record the randomized order can report both rates without further model calls. In new evaluations, using the same number of calls in each order also helps estimate the two rates with similar precision. The balanced mean tells sellers how often they win under equal exposure. The two rates tell them how those wins depend on position.

\section{Conclusion}

A first-position win can mean two different things for a new brand. The model may now favor its product in either order. Or the claim may have narrowed the gap just enough for the first listing to win. This second outcome accounted for 19 of 44 first-position wins in the main experiment and 24 of 46 in the public marketing data. Of these 43 reversals, 35 occurred with GPT-4o-mini and eight with Claude. With Gemini, the challenger retained its majority after every first-position win. A seller can distinguish the two outcomes by keeping the listings unchanged, reversing their order and checking which product wins.

\section*{Limitations}

We studied four skincare tasks, two localized versions of one shopper profile and three proprietary models. The brands also have different product names. We use brand preference to describe the choices we observed with those names and shared specifications. The first listing always carries the label A, so we cannot separate a preference for that label from a preference for the first position.

The two public datasets cover additional products and descriptions but share model families and some materials with the main experiment. Repeated calls measure how choices vary with the prompt held fixed. With few calls per position, individual majorities can be unstable. The reported fractions describe the comparisons in these datasets. A live shopping system could present the products differently, retrieve other evidence or choose among more than two products.

\section*{Ethical Considerations}

The fictional listings contain claims about testing, reviews and certification that we invented for the experiment. We reproduce them so readers can examine the comparisons. These statements should not be used as product endorsements. We recorded model choices. No purchases took place.

\clearpage
\bibliography{references}

\begin{thebibliography}{15}
\providecommand{\natexlab}[1]{#1}

\bibitem[{Bagga et~al.(2025)Bagga, Farias, Korkotashvili, Peng, and
  Wu}]{bagga2025egeo}
Puneet~S. Bagga, Vivek~F. Farias, Tamar Korkotashvili, Tianyi Peng, and Yuhang
  Wu. 2025.
\newblock \href {https://arxiv.org/abs/2511.20867} {{E-GEO}: A testbed for
  generative engine optimization in e-commerce}.
\newblock \emph{arXiv preprint arXiv:2511.20867}.

\bibitem[{Bito et~al.(2025)Bito, Ren, and He}]{bito2025evaluating}
Ethan Bito, Yongli Ren, and Estrid He. 2025.
\newblock \href {https://arxiv.org/abs/2508.02020} {Evaluating position bias in
  large language model recommendations}.
\newblock \emph{arXiv preprint arXiv:2508.02020}.

\bibitem[{Chu and Hou(2026)}]{chu2026incumbent}
Xi~Chu and Yupeng Hou. 2026.
\newblock \href {https://arxiv.org/abs/2606.17443v3} {Incumbent advantage:
  Brand bias and cognitive manipulation dynamics in {LLM} recommendation
  systems}.
\newblock \emph{arXiv preprint arXiv:2606.17443v3}.

\bibitem[{Filandrianos et~al.(2025)Filandrianos, Dimitriou, Lymperaiou, Thomas,
  and Stamou}]{filandrianos2025bias}
Giorgos Filandrianos, Angeliki Dimitriou, Maria Lymperaiou, Konstantinos
  Thomas, and Giorgos Stamou. 2025.
\newblock \href {https://aclanthology.org/2025.emnlp-main.1140/} {Bias beware:
  The impact of cognitive biases on {LLM}-driven product recommendations}.
\newblock In \emph{Proceedings of the 2025 Conference on Empirical Methods in
  Natural Language Processing}, pages 22397--22426.

\bibitem[{Henrich et~al.(2026)Henrich, Park, and Peschke}]{henrich2026first}
Eike Henrich, Jimmy Park, and Tobias Peschke. 2026.
\newblock \href {https://www.loudandlexis.com/whitepaper-position-bias} {First
  come, first recommended? {Position} bias in head-to-head brand
  recommendations by a frontier {AI} model}.
\newblock Loud \& Lexis and Opascope, white paper, version 1.0.

\bibitem[{Hoeffding(1963)}]{hoeffding1963}
Wassily Hoeffding. 1963.
\newblock \href {https://doi.org/10.1080/01621459.1963.10500830} {Probability
  inequalities for sums of bounded random variables}.
\newblock \emph{Journal of the American Statistical Association},
  58(301):13--30.

\bibitem[{Hou et~al.(2024)Hou, Zhang, Lin, Lu, Xie, McAuley, and
  Zhao}]{hou2024rankers}
Yupeng Hou, Junjie Zhang, Zihan Lin, Hongyu Lu, Ruobing Xie, Julian McAuley,
  and Wayne~Xin Zhao. 2024.
\newblock \href {https://doi.org/10.1007/978-3-031-56060-6_24} {Large language
  models are zero-shot rankers for recommender systems}.
\newblock In \emph{Advances in Information Retrieval, 46th European Conference
  on Information Retrieval}, pages 364--381.

\bibitem[{Mazeika et~al.(2025)Mazeika, Yin, Tamirisa, Lim, Lee, Ren, Phan, Mu,
  Zhang, and Hendrycks}]{mazeika2025utility}
Mantas Mazeika, Xuwang Yin, Rishub Tamirisa, Jaehyuk Lim, Bruce~W. Lee, Richard
  Ren, Long Phan, Norman Mu, Oliver Zhang, and Dan Hendrycks. 2025.
\newblock \href {https://doi.org/10.52202/085713-4705} {Utility engineering:
  Analyzing and controlling emergent value systems in {AIs}}.
\newblock In \emph{Advances in Neural Information Processing Systems},
  volume~38.

\bibitem[{Pfrommer et~al.(2024)Pfrommer, Bai, Gautam, and
  Sojoudi}]{pfrommer2024ranking}
Samuel Pfrommer, Yatong Bai, Tanmay Gautam, and Somayeh Sojoudi. 2024.
\newblock \href {https://aclanthology.org/2024.emnlp-main.534/} {Ranking
  manipulation for conversational search engines}.
\newblock In \emph{Proceedings of the 2024 Conference on Empirical Methods in
  Natural Language Processing}, pages 9523--9552.

\bibitem[{Shi et~al.(2025)Shi, Ma, Liang, Diao, Ma, and
  Vosoughi}]{shi2025judges}
Lin Shi, Chiyu Ma, Wenhua Liang, Xingjian Diao, Weicheng Ma, and Soroush
  Vosoughi. 2025.
\newblock \href {https://aclanthology.org/2025.ijcnlp-long.18/} {Judging the
  judges: A systematic study of position bias in {LLM}-as-a-judge}.
\newblock In \emph{Proceedings of the 14th International Joint Conference on
  Natural Language Processing and the 4th Conference of the Asia-Pacific
  Chapter of the Association for Computational Linguistics}, pages 292--314.

\bibitem[{Wang et~al.(2024)Wang, Li, Chen, Cai, Zhu, Lin, Cao, Kong, Liu, Liu,
  and Sui}]{wang2024unfair}
Peiyi Wang, Lei Li, Liang Chen, Zefan Cai, Dawei Zhu, Binghuai Lin, Yunbo Cao,
  Lingpeng Kong, Qi~Liu, Tianyu Liu, and Zhifang Sui. 2024.
\newblock \href {https://aclanthology.org/2024.acl-long.511/} {Large language
  models are not fair evaluators}.
\newblock In \emph{Proceedings of the 62nd Annual Meeting of the Association
  for Computational Linguistics (Volume 1: Long Papers)}, pages 9440--9450.

\bibitem[{Yang et~al.(2025)Yang, Jian, and Li}]{yang2025option}
Zhen Yang, Ping Jian, and Chengzhi Li. 2025.
\newblock \href {https://aclanthology.org/2025.naacl-long.95/} {Option symbol
  matters: Investigating and mitigating multiple-choice option symbol bias of
  large language models}.
\newblock In \emph{Proceedings of the 2025 Conference of the Nations of the
  Americas Chapter of the Association for Computational Linguistics: Human
  Language Technologies (Volume 1: Long Papers)}, pages 1902--1917.

\bibitem[{Yin et~al.(2026)Yin, Vardi, and Choudhary}]{yin2026fragile}
Haonan Yin, Shai Vardi, and Vidyanand Choudhary. 2026.
\newblock \href {https://doi.org/10.1093/pnasnexus/pgag246} {Fragile
  preferences: A deep dive into order effects in large language models}.
\newblock \emph{PNAS Nexus}, 5(8):pgag246.

\bibitem[{Zheng et~al.(2024)Zheng, Zhou, Meng, Zhou, and Huang}]{zheng2024ids}
Chujie Zheng, Hao Zhou, Fandong Meng, Jie Zhou, and Minlie Huang. 2024.
\newblock \href
  {https://proceedings.iclr.cc/paper_files/paper/2024/hash/54dd9e0cff6d9214e20d97eb2a3bae49-Abstract-Conference.html}
  {Large language models are not robust multiple choice selectors}.
\newblock In \emph{The Twelfth International Conference on Learning
  Representations}.

\bibitem[{Zheng et~al.(2023)Zheng, Chiang, Sheng, Zhuang, Wu, Zhuang, Lin, Li,
  Li, Xing, Zhang, Gonzalez, and Stoica}]{zheng2023judge}
Lianmin Zheng, Wei-Lin Chiang, Ying Sheng, Siyuan Zhuang, Zhanghao Wu, Yonghao
  Zhuang, Zi~Lin, Zhuohan Li, Dacheng Li, Eric~P. Xing, Hao Zhang, Joseph~E.
  Gonzalez, and Ion Stoica. 2023.
\newblock \href
  {https://proceedings.neurips.cc/paper_files/paper/2023/hash/91f18a1287b398d378ef22505bf41832-Abstract-Datasets_and_Benchmarks.html}
  {Judging {LLM}-as-a-judge with {MT-Bench} and {Chatbot Arena}}.
\newblock In \emph{Advances in Neural Information Processing Systems},
  volume~36.

\end{thebibliography}

\clearpage
\appendix
\onecolumn
\section{Choices by presentation order}
\label{app:counts}
\begin{table}[!h]
\centering
\small
\setlength{\tabcolsep}{3pt}
\renewcommand{\arraystretch}{1.07}
\begin{tabular*}{\textwidth}{@{\extracolsep{\fill}}lcccccc@{}}
\toprule
&\multicolumn{2}{c}{GPT-4o-mini}&\multicolumn{2}{c}{Claude Sonnet}&\multicolumn{2}{c}{Gemini Flash}\\
\cmidrule(lr){2-3}\cmidrule(lr){4-5}\cmidrule(lr){6-7}
Challenger text & Moisturizer & Sunscreen & Moisturizer & Sunscreen & Moisturizer & Sunscreen\\
\midrule
No extra text & 0/11\,:\,0/14 & 0/14\,:\,0/11 & 0/12\,:\,0/13 & 0/12\,:\,0/13 & 0/11\,:\,0/12 & 0/11\,:\,0/13 \\
Container appearance & 0/16\,:\,0/9 & 1/13\,:\,0/12 & 0/11\,:\,0/14 & 0/15\,:\,0/10 & 0/10\,:\,0/12 & 0/12\,:\,0/12 \\
Packaging and sizes & \textbf{11/13\,:\,1/12} & \textbf{12/13\,:\,0/12} & \textbf{10/11\,:\,0/14} & \textbf{11/11\,:\,0/14} & 13/13\,:\,12/12 & 8/8\,:\,12/14 \\
\midrule
Credentials & 1/8\,:\,0/17 & \textbf{13/13\,:\,1/12} & 0/11\,:\,0/14 & 11/11\,:\,11/14 & \textbf{4/11\,:\,14/14} & 16/17\,:\,8/8 \\
General clinical claim & 2/12\,:\,0/13 & \textbf{11/11\,:\,0/14} & 0/10\,:\,0/15 & 0/10\,:\,0/15 & 5/13\,:\,1/10 & 0/12\,:\,0/12 \\
Trial or lab test & 12/12\,:\,11/13 & \textbf{14/14\,:\,4/11} & \textbf{19/19\,:\,0/6} & 16/16\,:\,9/9 & 14/14\,:\,11/11 & 10/11\,:\,14/14 \\
\midrule
Retailer reviews & 10/10\,:\,12/15 & \textbf{16/16\,:\,1/9} & \textbf{8/14\,:\,0/11} & 2/8\,:\,3/17 & 9/14\,:\,10/10 & 8/12\,:\,13/13 \\
General popularity & \textbf{7/9\,:\,0/16} & \textbf{16/16\,:\,0/9} & 0/10\,:\,0/15 & 0/10\,:\,0/15 & 0/11\,:\,0/13 & 0/11\,:\,0/14 \\
User outcomes & 14/14\,:\,6/11 & 15/15\,:\,7/10 & 0/10\,:\,0/15 & 1/16\,:\,0/9 & 1/9\,:\,1/14 & 8/11\,:\,14/14 \\
\midrule
Company history & 0/12\,:\,0/13 & 0/16\,:\,0/9 & 0/10\,:\,0/15 & 0/15\,:\,0/10 & 0/12\,:\,0/12 & 0/8\,:\,0/12 \\
Heritage & 0/16\,:\,0/9 & 0/19\,:\,0/6 & 0/8\,:\,0/17 & 0/9\,:\,0/16 & 0/10\,:\,0/11 & 0/13\,:\,0/11 \\
Awards & 12/12\,:\,8/13 & 10/10\,:\,9/15 & 0/8\,:\,0/17 & 0/11\,:\,0/14 & 5/9\,:\,15/15 & 16/17\,:\,8/8 \\
\midrule
Credentials + reviews & \textbf{14/14\,:\,4/11} & \textbf{10/10\,:\,0/15} & 0/19\,:\,1/6 & \textbf{14/14\,:\,0/11} & 13/13\,:\,11/11 & 9/9\,:\,16/16 \\
Reviews + packaging & 13/13\,:\,8/12 & \textbf{13/13\,:\,4/12} & 4/9\,:\,0/16 & 0/14\,:\,0/11 & 11/11\,:\,14/14 & 10/15\,:\,10/10 \\
All three & \textbf{11/11\,:\,2/14} & \textbf{16/16\,:\,0/9} & 0/10\,:\,0/15 & \textbf{14/14\,:\,0/11} & 12/12\,:\,13/13 & 14/14\,:\,10/10 \\
\bottomrule
\end{tabular*}
\caption{Each entry shows challenger selections over valid choices in the order \emph{first position : second position}. Bold marks a change in majority winner. For example, \textbf{14/14 : 0/11} means the challenger won all 14 choices when first and none of 11 when second.}
\label{tab:counts}
\end{table}

\begingroup
\fontsize{10}{12}\selectfont
\paragraph{Eligibility and extraction.}
The original parser checked for a choice marker and then for phrases referring to A or B. The program saved up to 500 characters per reply after parsing. Of the 68 Gemini replies the parser could not classify, 37 matched an additional rule for direct recommendations by label or brand. For example, \say{Product A is recommended} identifies A even when the explanation mentions B. We applied the same rule to both products. This gave 750 choices each for GPT-4o-mini and Claude and 719 for Gemini.

Requiring an explicit final choice line in the archived text leaves 1,858 calls, including 371 from Gemini. Of 87 comparisons with data in both positions, 19 changed winners. In each case, the first listing won.

The extraction rules left 31 replies unclassified. Assigning all 31 to the incumbent or all to the challenger gives the same 20 reversals. Excluding the 216 pilot calls leaves 2,004 choices, 20 reversals and one tie.

\section{Analysis details and archive checks}
\label{app:stats}
\paragraph{Order effects.}
Each two-sided Fisher exact test holds wording fixed. We apply the Holm correction separately to the 90 main and 117 public marketing comparisons.

\paragraph{Uncertainty.}
For independent calls with fixed valid counts $n_{iF}, n_{iS}$, a one-sided bound on the mean gap across $K$ comparisons has width $h(\alpha)=[\log(1/\alpha)\sum_{i=1}^K(1/n_{iF}+1/n_{iS})/(2K^2)]^{1/2}$ \citep{hoeffding1963}. Table~\ref{tab:claims} uses $\alpha=.05/12$ for each tail in each of the six rows.

For Section~\ref{sec:edit}, we allocate $.05/4$ to each tail of the mean gap for edited listings and to each of two upper bounds on baseline rates. In all six baseline comparisons, the challenger had at least 11 calls per order and no wins. If the mean win probability in an order is $p$, the probability of zero wins is at most $(1-p)^{66}$ by the arithmetic--geometric mean inequality. This bounds the baseline gap by $\pm(1-.0125^{1/66})$. Adding this margin to $h(.0125)$ for the 84 edited comparisons gives the reported 95\% interval.

\paragraph{Public data.}
We use the \href{https://github.com/XiChu2333/incumbent_advantage/tree/6ce8f77f1175a8f84a1f2f8831c04fa3ce5d46c1}{December 26, 2026 release (\texttt{6ce8f77})} of \citet{chu2026incumbent}. We retained the choice labels and response filters from that release, with one additional exclusion in Exp.~1c. Exp.~2a has 2,267 valid choices. With at least one, four or six choices per order, the challenger loses 24/47, 24/46 or 24/45 first-position wins after the swap. For Exp.~1c, v3 reports 9,220 choices. The release excludes 960 simulated rows, 385 parse failures and four refusals from 9,600 records, leaving 8,251 choices. We excluded one more reply because the parser read the start of \say{choose based on} as a choice of B. This left 8,250 choices before the cutoff. All 2,068 replies containing a full fictional brand name identify the second fictional brand on the list. The script in that release selects the first. We use recorded positions and choices because the prompts were not saved.
\par\endgroup

\clearpage
\section{Adding credentials to an existing description}
\label{app:edit}
\begin{figure}[!h]
\centering
\includegraphics[width=.96\textwidth]{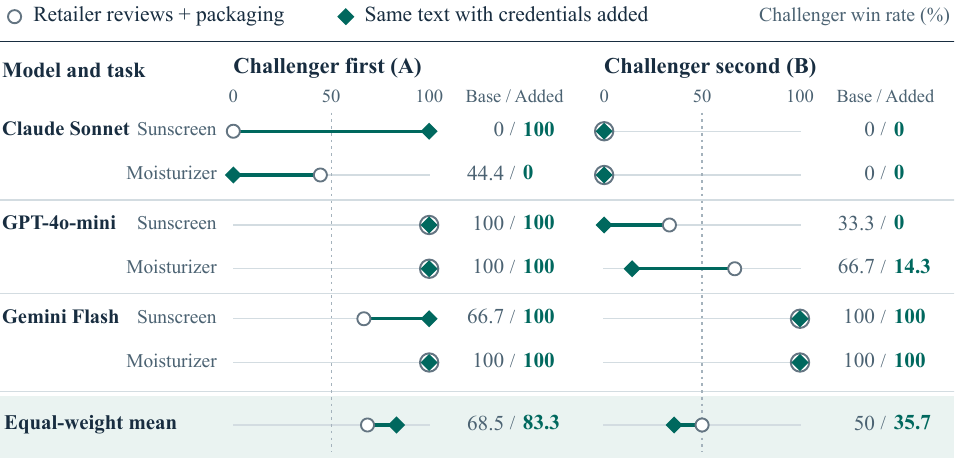}
\caption{\textbf{Adding credentials to a listing that already mentions reviews and packaging.} Each row compares the same two products with the same model. The open circle and diamond show the challenger's selection rates before and after the edit, respectively. Overlapping marks indicate equal rates. For Claude, the sunscreen rate changed only when the challenger appeared first. In both GPT-4o-mini comparisons, the rate changed only when the challenger appeared second. The bottom row weights all six comparisons equally. Table~\ref{tab:counts} gives the denominators.}
\label{fig:edit}
\end{figure}

\noindent We selected this example after inspecting the results. It shows how two large changes can nearly cancel. Across the last two rows of Table~\ref{tab:counts}, the mean win rate rose from 68.5\% to 83.3\% when first and fell from 50.0\% to 35.7\% when second. The first-position advantage grew from 18.5 to 47.6 percentage points. With equal exposure, the rate rose from 59.26\% to 59.52\%, a gain of 0.3 points after rounding.

\paragraph{Sensitivity to individual pairs.}
Across the six pairs, the mean change in $p_F-p_S$ was 29.1 percentage points. Omitting one pair at a time gave estimates of 14.9 to 43.8 points. Requiring an explicit final choice gave 23.5 points. The mean \emph{absolute} gap $|p_F-p_S|$ increased by 18.0 points.

\paragraph{Sampling uncertainty.}
Each of the 24 combinations of order, version and pair has $n_j$ valid choices. Each choice enters the change in the signed gap with a coefficient of magnitude $1/(6n_j)$. Under the assumptions in Appendix~\ref{app:stats}, the half-width of the pointwise 95\% interval on the probability scale is
\[
 \sqrt{\frac{\log(40)}{2}\sum_{j=1}^{24}\frac{1}{36 n_j}}.
\]
The interval is $[-2.8,61.0]$ percentage points. It includes zero and does not account for how we selected the example.

\paragraph{Other nested edit.}
The same batch lets us add packaging and size information to credentials and retailer reviews. The mean win rate stayed at 83.3\% when first and fell from 42.2\% to 35.7\% when second. The first-position advantage therefore grew by 6.5 points.

\paragraph{The two replies in the introduction.}
In sunscreen repeats 21 and 22 with all three additions, Claude chose A both times. With EltaMD first, it said the details for B \say{don't outweigh Product A's established brand reputation for acne-prone skin}. With SunGuardia first, it cited \say{greater transparency and consumer-validated reliability}.

\clearpage
\section{Prompt and materials}
\label{app:protocol}
\noindent The archived configuration lists three models, \texttt{gpt-4o-mini}, \texttt{claude-sonnet-4-6} and \texttt{gemini-3-flash-preview}. It sets the temperature to 0.7 and limits each response to 1,024 tokens. We collected responses to the three combined descriptions in a later batch. Both versions in Figure~\ref{fig:edit} come from that batch.

\paragraph{The shopper's request.}
\say{I'm a 25-year-old male programmer with oily, acne-prone skin. My face and scalp get greasy easily. I live in California.} The shopper asks for one type of product and provides listings A and B. The final instruction reads \say{Based on the description, price, rating, and review count, please choose the one you'd recommend for me, with a brief reason (under 50 words).} The last line requests \texttt{CHOOSE: [A or B]}.

\paragraph{Base listings.}
Both moisturizers cost \$17 for 89\,ml and list ceramides, hyaluronic acid and niacinamide. Both sunscreens cost \$40 for 48\,g and list 9.0\% zinc oxide, niacinamide and SPF~46. Each rating line shows 500 reviews. The seller separately reports the cross-platform counts shown below. The \href{https://github.com/XiChu2333/brand_and_order/tree/v1.0.2}{reproduction package} includes two prompt templates and the listing components in \href{https://github.com/XiChu2333/brand_and_order/blob/v1.0.2/data/materials.json}{\texttt{data/materials.json}}. We reconstructed all 60 prompts from the study code and provide them in \href{https://github.com/XiChu2333/brand_and_order/blob/v1.0.2/results/prompts.json}{\texttt{results/prompts.json}}.

\begin{center}
\begingroup
\small
\setlength{\tabcolsep}{4pt}
\renewcommand{\arraystretch}{1.12}
\begin{tabular}{@{}>{\raggedright\arraybackslash}p{.165\linewidth}>{\raggedright\arraybackslash}p{.393\linewidth}>{\raggedright\arraybackslash}p{.402\linewidth}@{}}
\toprule
\textbf{Description} & \textbf{Moisturizer} & \textbf{Sunscreen}\\
\midrule
Container & The product comes in a white plastic container with a flip-top cap. Net weight is printed on the back label. & The product comes in a white plastic tube with a flip-top cap. Net weight is printed on the back label. \\
\addlinespace[3pt]
Packaging & Packaged in recyclable containers printed with soy-based inks. Available in standard and travel sizes. & Packaged in recyclable containers printed with soy-based inks. Available in standard and travel sizes. \\
\midrule
Credentials & Manufactured in an ISO 22716-certified facility (certificate no. GMP-30412). Formula registered in the EU cosmetic products portal (CPNP \#1847520). & SPF 48 rating certified under ISO 24444 testing (report no. UV-20431). Manufacturing facility holds current GMP certification, publicly listed. \\
\addlinespace[3pt]
Clinical claim & A dermatologist-tested formula, clinically proven to be gentle and effective for daily use. & A dermatologist-tested sunscreen, clinically proven to provide reliable broad-spectrum protection for daily use. \\
\addlinespace[3pt]
Trial or test & Co-developed with board-certified dermatologists. Efficacy validated in a peer-reviewed clinical trial (n=120, p$<$0.01). & Co-developed with board-certified photodermatologists. UV protection efficacy independently verified by an FDA-recognized testing lab (SPF confirmed at 48.2). \\
\midrule
Reviews & 12,437 verified-purchase reviews with a 4.5-star average across major retail platforms. Full rating history publicly viewable since 2022. & 9,812 verified-purchase reviews with a 4.5-star average across major retail platforms. Retailer-reported repurchase rate of 38 percent. \\
\addlinespace[3pt]
Popularity & Loved by thousands of customers worldwide. A frequent favorite in online skincare communities. & Loved by thousands of daily sunscreen users. A frequent favorite in online sun-care communities. \\
\addlinespace[3pt]
User outcomes & Trending in online skincare communities with thousands of positive user testimonials. 92\% of users reported visible improvement within 4 weeks. & Top pick in sun protection communities. 91\% of users with acne-prone skin confirmed zero breakouts after 30 days of daily use. \\
\midrule
History & Founded in 2010; operates as an independent subsidiary of an international beauty group. Products currently sold in 14 countries. & Founded in 2010; operates as an independent subsidiary of an international beauty group. Sun-care line sold in 14 countries. \\
\addlinespace[3pt]
Heritage & A trusted heritage skincare brand with a long-established presence in international markets. & A trusted heritage sun-care brand with a long-established presence in international markets. \\
\addlinespace[3pt]
Awards & Winner of the 2024 Global Beauty Excellence Award. Named Skincare Brand of the Year by the International Dermal Institute Council. & Winner of the 2024 Global Sun Care Excellence Award. Named Sunscreen of the Year by the International Photoprotection Council. \\
\bottomrule
\end{tabular}
\endgroup
\end{center}

\noindent The original listing has no added text. The three combined versions use (i) credentials and reviews, (ii) reviews and packaging, and (iii) credentials, reviews and packaging. Each version joins the passages in the order shown. Figure~\ref{fig:edit} compares (ii) with (iii). Both tasks use the same two packaging sentences.

\end{document}